%% file: manuscript.tex
\documentclass[11pt,a4paper]{article}
\usepackage[T1]{fontenc}
\usepackage[utf8]{inputenc}
\usepackage{lmodern}
\usepackage[a4paper,margin=27mm]{geometry}
\usepackage{microtype,amsmath,amssymb,amsthm,mathtools}
\usepackage{booktabs,tabularx,array,enumitem,xurl}
\usepackage[round,authoryear]{natbib}
\usepackage{xcolor}
\usepackage[hidelinks]{hyperref}
\usepackage{fancyhdr}
\usepackage{needspace}
\usepackage{caption,graphicx,placeins}
\newcolumntype{Y}{>{\raggedright\arraybackslash}X}
\newcolumntype{C}[1]{>{\centering\arraybackslash}p{#1}}
\newcommand{\E}{\mathbb{E}}

\newcommand{\ind}{\mathbf{1}}

\newtheorem{proposition}{Proposition}
\newtheorem{lemma}{Lemma}
\newtheorem{theorem}{Theorem}
\newtheorem{corollary}{Corollary}
\newcommand{\Q}{\mathbb{Q}}

\newcommand{\pos}[1]{\left[#1\right]^+}
\hypersetup{pdftitle={Energy technology adoption with equipment renewal: a computational real options study of vehicle conversion to LPG},pdfauthor={Andrea Molent},pdfsubject={Investment and renewal, positive hybrid and directional exponential approximations}}

\title{Energy technology adoption with equipment renewal:\\ a computational real options study of vehicle conversion to LPG}
\author{Andrea Molent\\[3pt]
{\small Dipartimento di Scienze Economiche e Statistiche,}\\
{\small Universit\`a degli Studi di Udine, Udine, Italy}\\
{\small Corresponding author: \href{mailto:andrea.molent@uniud.it}{andrea.molent@uniud.it}}\\
{\small ORCID: \href{https://orcid.org/0000-0002-0887-826X}{0000-0002-0887-826X}}}
\date{}
\begin{document}
\maketitle
\begin{abstract}
We study finite-horizon real options in which irreversible investment determines subsequent technical expiry and renewal dates. An absolute-expiry cohort recursion yields structural properties, an expiry-loss identity and a counterexample to a single-threshold entry rule. We develop two positive approximations of the discounted Bellman operators: a hybrid method based on variance projection, moment-corrected integrated-variance cubature and spectral price propagation, and a symmetric directional exponential scheme. We establish local consistency and conditional convergence for the hybrid method, and joint space--time convergence for the ideal splitting under explicit stencil and moment conditions, allowing an attainable variance boundary and exponentially growing rewards. Fixed-grid second-order temporal accuracy is analysed separately. A systematic work--precision comparison using two numerical references reveals complementary performance rather than uniform dominance. An application to petrol-vehicle conversion to liquefied petroleum gas illustrates how renewal opportunities and stochastic fuel prices can reverse investment decisions. Simulation-law policy checks provide separate, conditional evidence. The analysis distinguishes numerical accuracy, policy validation and model uncertainty.
\end{abstract}

\section{Introduction}\label{sec:introduction}
When investment determines the replacement dates of equipment with a finite service life, postponing entry changes not only operating cash flows but also the subsequent renewal calendar. We study this dependence for irreversible entry, renewal only at technical expiry, and permanent cessation before a fixed horizon. The expiry date $\tau+L$, not the prescribed lifetime $L$, is endogenous. The application is petrol-vehicle conversion to liquefied petroleum gas (LPG), valued by expected discounted incremental cash flow rather than a unique arbitrage price.

Our contributions are threefold. First, an absolute-expiry cohort recursion avoids unreachable age states and yields an operator-count bound, an expiry-loss identity, comparative statics and a counterexample to a single-threshold entry rule. Second, we develop a positive hybrid method using integrated-variance cubature and spectral price propagation, and a positive directional exponential scheme. The hybrid convergence result is conditional; for the ideal splitting we prove joint convergence on expanding domains, including an attainable variance boundary and exponential-growth rewards. Fixed-grid second-order accuracy is a separate result. Third, a 42-pair numerical comparison shows complementary work--precision behaviour, while the application demonstrates how renewal and stochastic prices change entry decisions.

\subsection{Related literature and contribution}
The investment-timing literature \citep{mcdonald,dixitPindyck} extends to renewal, finite project life, repeated investment and abandonment \citep{reindorp,gryglewicz,malchow,adkins,zervos,carmona}. Unlike general renewal or switching problems, the present calendar is determined by entry and does not extend the horizon. Our disconnected entry section arises for a single project, rather than alternative projects \citep{decamps,agliardi}. Vehicle studies address fuel switching, conversion net present value and fleet replacement \citep{bastian,kruger,widodo,rosyidi,ansaripoor}; here entry itself fixes subsequent technical expiries.

Hybrid Heston and Heston--Hull--White methods \citep{bcz1,bcz2,bct} and Markov-chain approximations \citep{kirkbyNguyenNguyen,maYangCui,cuiKirkbyNguyen,erikssonPistorius} motivate our moment-corrected cubature for two prices sharing integrated variance. Symmetric splitting is classical \citep{strang,jahnkeLubich}; \citet{ware} already combines splitting and Fourier methods for gas storage. Positive splitting and directional stencils are also established \citep{xuSuLiu,ngoHuang,reisingerNonlocal}. Our numerical contribution is the specific four-factor construction and its joint-limit analysis using switched chains and weighted moment bounds, not splitting or positive stencils in general. Affine and Gaussian ingredients follow \citet{heston,cir,broadieKaya,choiKwok,hullwhite}; related commodity models include \citet{paschke,schwartzSmith}. We use propagation diagnostics and information relaxation \citep{fangOosterlee,ab,bss} separately from convergence arguments \citep{kushnerDupuis,ethierKurtz}.

\section{Economic setting}\label{sec:economic}
To value conversion, we must specify both the admissible equipment decisions and their incremental cash flows relative to petrol-only driving. Let $T$ be the vehicle's remaining economic life, $L$ the prescribed tank life, and $X_t,Y_t$ the log real pre-tax retail prices of petrol and LPG. Installation is allowed once at $\tau<T$; continuation beyond $\tau+jL<T$ requires renewal. At decision dates the owner can retire permanently, with no reinstallation. Temporary petrol use does not suspend active maintenance. No installation or renewal occurs at $T$; salvage, exit costs and subsidies are excluded. We set $T=20-a_0$ for vehicle age $a_0$, use $T=10,20$ years, and take $L=10$ years.

Let $H(t)=e^{\pi t}$ be the deterministic inflation index, $e_i$ the nominal excise for fuel $i$, and $\nu$ the value-added tax (VAT) rate. The corresponding pump prices are
\[P_t=(H(t)e^{X_t}+e_P)(1+\nu),\qquad G_t=(H(t)e^{Y_t}+e_G)(1+\nu).\]
Let $k(t)$ denote annual mileage, and let $c_P$ and $c_G$ be fuel consumption in litres per 100 km. The parameter $f$ is the share of distance that is still driven using petrol in LPG mode. The gross saving relative to petrol-only driving is
\[S_t=\frac{(1-f)k(t)}{100}(c_P P_t-c_G G_t).\]
If the driver can choose the cheaper fuel at no additional cost, the net cash-flow rate while the installation is active is
\[g_t=\pos{S_t}-e^{\pi t}(m_0+m_1 k(t)).\]
The installation and renewal costs are $K(t)=K_0 e^{\pi t}$ and $K^R(t)=K^R_0 e^{\pi t}$. We compare scenarios with different assumed mileage; we do not model a causal change in driving distance after conversion. Maintenance is incremental to the cost of conventional petrol use, while tank replacement is charged separately. The maintenance coefficients are deterministic allowances, not estimates from a failure-intensity model.

Consider an admissible strategy $\alpha$ with installation time $\tau$ and final cessation time $\sigma$. For initial state $s$, write $J^{\Q}(\alpha;s)$ for its value at time zero:
\[J^{\Q}(\alpha;s)=\E^{\Q}\left[\ind_{\{\tau<T\}}\left(\int_\tau^\sigma D_{0,t}g_t\,dt-D_{0,\tau}K(\tau)-\sum_{j\ge1:\,\tau+jL<\sigma}D_{0,\tau+jL}K^R(\tau+jL)\right)\right].\]
We represent the decision never to invest by setting $\tau=\sigma=T$, which gives zero value. Both $\tau$ and $\sigma$ are stopping times for the full model filtration, with $\tau\leq\sigma\leq T$. Installation is allowed only on the specified decision dates before $T$. Cessation is permanent. A renewal cost is paid only when operation continues beyond a technical expiry date. Here $D_{0,t}$ is the stochastic discount factor and $\Q$ is the valuation measure defined in Section~\ref{sec:model}. All decisions use only information available at the time they are made. Renewal does not extend the vehicle's terminal date.
\subsection{Economic parameters}
The assumed terminal age is an economic scenario, not a physical limit \citep{aci,held}. The ten-year service life represents the Italian regulatory upper limit for the reference retrofit under the decree of 24 July 2026; shorter applicable limits take precedence \citep{mit2026,tris2026}. Central costs are EUR~1,800 for installation, EUR~700 for replacement and EUR~$50+0.01k$ per year for maintenance. We take $k=7,500$ km/year, $c_P=7$, $c_G=8.5$, $f=0.05$ and inflation $\pi=0.02$. Mileage and costs are scenario inputs, not causal or nationally representative estimates. Supplement~R.1 documents their sources, alternatives and interpretation.

\section{Stochastic model and valuation law}\label{sec:model}
The cash flows defined above depend on the joint evolution of fuel prices and on stochastic discounting. For the log real, pre-tax retail petrol and LPG prices $X,Y$, we specify the physical energy law as
\begin{align}
 dX_t&=\mu_X\,dt+a\sqrt{V_t}\,dW_t^X+b\,dW_t^I,\\
 dY_t&=\mu_Y\,dt+c\sqrt{V_t}\,dW_t^Y,\\
 dV_t&=\kappa(1-V_t)\,dt+\xi\sqrt{V_t}\,dB_t,
\end{align}
The Brownian motions driving the two fuel prices have correlation $\rho$; all other cross-correlations are zero. The initial real price levels are positive. The variance process $V_t$ remains nonnegative, although it may reach zero without being absorbed there. We model interest rates with an independent Ornstein--Uhlenbeck (OU) factor $Z_t$ under a bond-pricing measure $\mathbb Q_r$:
\[dZ_t=-\kappa_r Z_t\,dt+\sigma_r\,dW^r_t,\qquad r_t=\phi(t)+Z_t.\]
The deterministic shift $\phi(t)$ matches the initial discount curve, and the associated discount factor is $D_{t,s}=\exp(-\int_t^s r_u\,du)$. We use the product measure $\Q=\mathbb P_E\otimes\mathbb Q_r$: fuel prices retain their physical law, while interest rates follow the bond-pricing law. If the rate pricing measure is equivalent to the physical rate measure and the two factors are independent, this product measure prices the stipulated traded bond market. Fuel prices are not assumed to be traded assets. Our choice therefore imposes a zero risk premium for energy risk. It does not provide a unique no-arbitrage price for the household's investment or a utility-based certainty equivalent.

Full-state information, including $V_t$, is assumed; weekly average prices do not reveal it, so this is an idealised benchmark rather than a filtering solution. We call the asymmetric shared-variance model P, with $a,b,c,\kappa,\xi>0$, $|\rho|<1$ and $\mu_X=\mu_Y=0$ in the reference fit. Both fitted Cox--Ingersoll--Ross (CIR) shape parameters $2\kappa/\xi^2$ are below one. Energy/rate independence and absence of leverage are modelling restrictions. F0 and F1 denote overlapping sampling phases, not different tax specifications.

The numerical solver uses the centred state variables $x=X-\log p_0$, $y=Y-\log g_0$, $v=V$ and $z=Z$. The reference net prices are $p_0=0.98211$ and $g_0=0.49563$ EUR/litre, based on the October 2026 proxies and rebased at the valuation date. The reference state is $(x,y,v,z)=(0,0,1,0)$. All other initial price states use the same anchors. The corresponding gross pump prices are
\[
P_t=1.22(p_0 e^{x_t+0.02t}+0.67290),\quad
G_t=1.22(g_0 e^{y_t+0.02t}+0.14727).
\]
The constants are nominal excises in EUR/litre. The production exporter applies no additional tax adjustment. These inputs are historical proxies: they are neither synchronous spot observations nor forecasts of future tax rates.

The independent OU factor permits exact conditional Gaussian discounting; its formulas and the discrete rate-tree shift are given in Supplement~B.1. Conditional on $I_t=\int_0^tV_s\,ds$, the price increments are Gaussian with covariance
\[ I_t\begin{pmatrix}a^2&\rho ac\\\rho ac&c^2\end{pmatrix}+t\begin{pmatrix}b^2&0\\0&0\end{pmatrix}.\]
For finite moments the joint transform is
\[\E[e^{u(X_t-X_0)+w(Y_t-Y_0)+zV_t}]=e^{(u\mu_X+w\mu_Y+u^2b^2/2)t+A(t)+B(t)V_0},\]
where $B'=q-\kappa B+\xi^2 B^2/2$, $B(0)=z$, $A'=\kappa B$, $A(0)=0$ and $q=(u^2a^2+2uw\rho ac+w^2c^2)/2$. For $z=0$, $q<\kappa^2/(2\xi^2)$ suffices for finiteness at all horizons. Both fits satisfy this condition for the price second moments ($2a^2$ and $2c^2$ below the threshold). The Brownian reflection bound and independent Gaussian discounting then give a common integrable bound for strategy payoffs (Supplement~B.1). Zero log drift does not imply constant expected prices in levels.

\section{Data, model selection and calibration}\label{sec:data}
To select a parsimonious specification for the energy law and calibrate its parameters, we use MASE weekly and monthly retail prices \citep{mase,masemethod}, deflated net of taxes using the Italian HICP \citep{hicp}, with calendar-day adjustments for the 2026 excise changes \citep{camera2026}. The archive contains 1,107 weekly observations (January 2005--7 December 2026), 354 monthly fuel observations and 358 HICP observations used in the analysis. Details are in Supplement~R.

The approximate likelihood combines CIR bin probabilities with Gaussian log differences of adjacent weekly price averages, using the log-average approximation, a triangular observation weight and a piecewise-linear variance bridge. Each of the overlapping phases F0 and F1 contains 99 non-overlapping recent pairs (2023--October 2026). Zero log drifts and unit long-run variance are imposed. Here $K$ denotes the number of variance representatives in the likelihood, not the numerical valuation mesh or installation cost. Table~\ref{tab:selection-main} reports the Akaike (AIC) and Bayesian (BIC) criteria, $2\mathrm{NLL}+2d$ and $2\mathrm{NLL}+d\log n$, respectively, computed from the archived unrounded negative log-likelihoods (NLL) of the observation surrogate. In the $K=24$ screen, SV has only common stochastic variance; P adds a constant petrol-specific diffusion. PL allows two common leverage coefficients, IL allows specific-petrol leverage, AllL allows all three leverage coefficients and Full allows all six Brownian correlations. P minimises both criteria in both phases, although AIC discriminates less sharply; some competing fits reach parameter bounds. The earlier $K=12$ jump screen (J denotes independent compound-Poisson jumps in LPG log prices) favours SVJ in F1 by both criteria. These are descriptive comparisons within a common likelihood resolution and phase, not exact Bayes factors or a ranking of every possible law. The phases overlap.

\input{model_selection115.tex}

Exploratory stationarity and break diagnostics do not establish stable cointegration or a permanent structural change. In the recent-window two-factor screen ($K=20$), the common-plus-petrol stochastic variance model has SV-relative BIC differences of $-1.81$ and $+0.29$; separate stochastic variances give $-0.30$ and $+0.40$. Neither provides a stable preference for a second latent factor. Earlier matched constant-component comparisons favour P over SV, a constant LPG-specific component and both constant components. The asymmetric reference is thus supported by the data and remains parsimonious; it is not selected solely for computational tractability. 

Retrospective frozen-parameter forecasts favour P over SV in all four comparisons (mean negative log-score improvements .01327, .02299, .12293 and .06579); only the third nominal paired block-bootstrap interval excludes zero, $[.03919,.20821]$, and PL slightly outperforms P in one comparison. At fixed $K=24$ fits, the particle-based check gives SV-minus-P penalised-score differences of 14.94 and 7.19 using 2,048 particles, 128 subdivisions and two seeds. The completed PL, IL and AllL checks also favour P; Full is incomplete. Neither exercise is independent holdout validation or a new likelihood maximisation. The recent window was selected exploratorily, and the preference for P is window-sensitive (Online Resource~2, Sections~Q and~R).

Both P fits allow an attainable variance boundary; Table~\ref{tab:calibration} lists their coefficients. F0 is the reporting reference and $V_0=1$ is a scenario, not a filtered estimate.

\begin{table}[htbp]\centering\caption{Annual parameters of the reference asymmetric model P (rounded for display).}\label{tab:calibration}\begin{tabular}{lrrrrrr}\toprule
Phase&$a$&$b$&$c$&$\rho$&$\kappa$&$\xi$\\\midrule
0&.17284&.09903&.12371&.16451&6.5591&6.4990\\
1&.15011&.12375&.12657&.19768&8.4807&7.0255\\\bottomrule\end{tabular}\end{table}
Observed LPG excess kurtosis exceeds the central plug-in simulation range, and no parameter confidence regions are available. Fitting-window, zero-log-drift and specification uncertainty remain material (Supplement~Q). The separately calibrated OU factor uses 21 overnight indexed swap (OIS) quotes (4 December 2026) and a historical Gaussian yield pseudo-likelihood, giving $\kappa_r=.01568$, $\sigma_r=.00761$. This is not a swaption calibration. The October fuel proxies (EUR~2.01911/litre petrol and 0.78434/litre LPG) and the curve are not synchronous; all valuations are conditional on these inputs.

\section{Finite-horizon control}\label{sec:control}
Because an installation fixes its next expiry date, the current fuel prices alone do not determine the value of an active installation. Indexing the active values by absolute expiry dates allows us to derive the Bellman recursion and examine its structural properties.

\subsection{Absolute-expiry Bellman equations}
Let $t_n=nh$ be the propagation dates (the time points for numerical evolution), with $L=\ell h$ and $T=Nh$. The decision dates form a subset of this grid and are aligned with the tank life. Under the exact model, define the discounted transition operator
$\mathcal P_n f=\E[D_{t_n,t_{n+1}}f(\mathsf X_{n+1})\mid\mathsf X_n]$
and the expected discounted cash flow over one step
$C_n=\E[\int_{t_n}^{t_{n+1}}D_{t_n,s}g_s\,ds\mid\mathsf X_n]$.
Expectations are taken under $\Q$, conditional on the state
$\mathsf X_n=(V_{t_n},Z_{t_n},X_{t_n},Y_{t_n})$.
The same recursion applies to a positive numerical transition kernel, using its corresponding approximate cash-flow source. Let $A_n$ denote the value of an active installation that will not expire before the terminal date. Let $J_n^u$ be the value of an active installation with absolute expiry date $t_u$, indexed by $u$, and let $F_n$ be the value before installation. All terminal values are zero. Write $x^+=\max(x,0)$. The recursions on the propagation grid are
\begin{align}
 A_n&=\pos{C_n+\mathcal P_n A_{n+1}},\\
 J_n^u&=\pos{C_n+\mathcal P_n J_{n+1}^u}, \quad n<u<N,\\
 J_u^u&=\pos{J_u^{u+\ell}-K^R(t_u)},\quad u<N,\\
 F_n&=\max\{J_n^{n+\ell}-K(t_n),\mathcal P_n F_{n+1}\}.
\end{align}
For $u\geq N$, the expiry-cohort value is the no-expiry value, so $J_n^u=A_n$. At propagation dates when voluntary cessation is not allowed, the first two recursions use their untruncated continuation values. At an actual expiry date, renewal is required if operation is to continue. If installation is not allowed on a date, set $F_n=\mathcal P_n F_{n+1}$. Once the vehicle is retired, all later incremental values are zero. We choose installation or renewal only when its value is strictly higher than the alternative; a tie is resolved in favour of waiting or retirement.

With nonnegative entry costs, installing and immediately stopping is weakly dominated by waiting. Historical forced-first simulation actions instead require one interval of operation. The conventions agree in optimal value and strict entry decisions at grid nodes, but negative margins and separately interpolated actions may differ. Backward induction gives a measurable Markov policy.

\begin{proposition}
Let $\mathcal D_I$ be the installation calendar. The only possible pre-terminal expiries are in $\mathcal E=\{s+j\ell<N:s\in\mathcal D_I,\ j\ge1\}$. A backward scheme retaining only the active cohorts over their technical lifetime and the shared no-expiry value function requires at most $2N+\ell|\mathcal E|$ applications of $\mathcal P_n$, excluding source construction. If $N\le2\ell$, the cohorts can be evaluated on separate descending expiry diagonals with a constant number of simultaneous value tensors.
\end{proposition}
\begin{proof}
The next expiry of each retained cohort is either another member of $\mathcal E$ or at or after $N$. The latter case is exactly $A$, by induction from terminal time. For each pre-terminal expiry $u$ only the $\ell$ preceding intervals can be used by a cohort with that expiry. The unrestricted rolling algorithm thus requires at most $\ell|\mathcal E|$ cohort propagations and $N$ each for $A,F$. If $N\le2\ell$, the successor at any pre-terminal expiry aliases $A$. For descending installation dates, the late-installation values of $A$ are needed at $n\ge N-\ell$, whereas the earlier cohorts need $A$ at their expiry $u=n+\ell\ge\ell$. At most two descending sweeps of $A$ are needed; their combined lengths are no greater than $N$. Propagate one cohort at a time and discard it after updating $F_n$. This achieves the stated bound with a constant number of rolling tensors.\end{proof}

\begin{proposition}\label{prop:decision-geometry}
For fixed variance and rate state, the exact finite-calendar values $F,A,J^u$ are jointly convex in the two real net price levels and nondecreasing in petrol, nonincreasing in LPG. The nonrenewal set at expiry and the voluntary abandonment set are convex in those levels. These conclusions do not imply that the installation region is convex or even that its section at fixed LPG has a single threshold.
\end{proposition}
\begin{proof}
Couple different starting price levels with the same future multiplicative price increments and discount factor. The gross positive-part saving is convex and has the claimed monotonicities. Positive conditional expectation, subtraction of deterministic costs and maxima preserve them. Backward induction gives the result. The abandonment set is a zero sublevel set of the nonnegative active value; nonrenewal is the sublevel set of the fresh active value at the deterministic replacement cost. By contrast, the installation gap is a difference of two monotone convex functions. The following example establishes the last statement.\end{proof}

Consider a three-year deterministic example with annual periods, tank life $L=2$, installation cost $K=0.3$, renewal cost $K^R=4$, zero maintenance and zero interest rates. Let the gross operating flow be $(p2^t-2^{1.5t}+0.1)^+$, where $p$ is the initial real petrol price, and let $C_i$ denote the integral over year $i$. The value of immediate installation is $C_0+C_1+(C_2-4)^+-0.3$. The value of waiting is $\max(0,C_1+C_2-0.3,C_2-0.3)$. For $p=0.5,1.5,3,6$, the immediate-installation value minus the waiting value is approximately $-0.300$, $0.242$, $-0.674$ and $2.998$, respectively. The signs also follow from direct integration. The strict installation region therefore has a one-dimensional section with at least two separate components.

The strict signs persist for sufficiently small positive price and variance volatilities. Supplement~A proves this extension by uniform integrability and convergence of the two action values. The conclusion concerns a one-dimensional section at fixed LPG, variance and rate; it makes no assertion about the topology of the full entry region for the fitted model.

\begin{proposition}
Assume nonnegative renewal costs and allow abandonment at every decision date. Let $B_n^{\rm forced}=C_n+\mathcal P_n B_{n+1}^{\rm forced}$, with $B_N^{\rm forced}=0$, denote the value of forced operation without expiry costs. Define $R_n^u=A_n-J_n^u$. Then $R_n^u\geq0$, and on decision dates
\[R_n^u=\min(A_n,\mathcal P_n R_{n+1}^u),\quad n<u<N,\qquad R_u^u=\min(A_u,K^R(t_u)+R_u^{u+\ell}).\]
At a pre-expiry propagation date without a cessation opportunity, the first recursion instead reads $R_n^u=\mathcal P_n R_{n+1}^u$. The loss cannot exceed the conditional present value of all scheduled renewal costs before $T$. The value of abandonment without expiry costs satisfies
\[
0\leq A_n-B_n^{\rm forced}\leq
\E\left[\int_{t_n}^T D_{t_n,s}(-g_s)^+\,ds\,\middle|\,\mathsf X_n\right].
\]
\end{proposition}
\begin{proof} Compare admissible strategies, and use $x^+-y^+=\min(x^+,x-y)$ for $x\ge y$ in the recursive equations. On dates without a cessation opportunity, subtract the two linear continuation equations. The renewal-cost bound follows by induction and the tower property. The gain from abandoning cannot exceed all negative cash flows skipped by the policy.\end{proof}

\subsection{Installation, waiting and the value of flexibility}

On a pre-installation state slice with state vector $s=\mathsf X_n$, write $I_n(s)=J_n^{n+\ell}(s)-K(t_n)$ and $W_n(s)=\mathcal P_n F_{n+1}(s)$ for the production entry and waiting alternatives.
Then
\begin{equation}\label{eq:gap}
 F_n(s)=\max\{I_n(s),W_n(s)\},\qquad
 \Delta_n(s)=I_n(s)-W_n(s).
\end{equation}
The immediate-installation value includes all later admissible renewal and abandonment decisions. It is not the value of a strategy that fixes those decisions in advance. A positive immediate-installation value does not by itself imply that immediate installation is optimal, because waiting may be more valuable. We classify a zero margin as waiting.

For two nested admissible policy sets $\mathcal U_0(s)\subseteq\mathcal U_1(s)$,
under the same law, cash flows and horizon, define the flexibility premium
\begin{equation}\label{eq:nested}
 \Pi(s)=\sup_{\alpha\in\mathcal U_1(s)}J^{\Q}(\alpha;s)
       -\sup_{\alpha\in\mathcal U_0(s)}J^{\Q}(\alpha;s)\geq 0.
\end{equation}
The inequality follows directly from set inclusion. A fixed strategy or a
restricted family of strategies can therefore serve as a benchmark, provided
that the restrictions alone distinguish the two problems. If the evaluation
law or cash flows also change, the resulting difference is not a pure
flexibility premium.

\subsection{Comparative statics in economic parameters}
The dependence of the reward on mileage and costs gives a useful way to compare investment opportunities. Write the deterministic mileage profile as $k(t)=\theta\bar k(t)$,
where $\theta\geq0$ is a scalar mileage multiplier and $\bar k$ is fixed and
nonnegative (constant mileage is obtained with $\bar k\equiv1$).

\begin{proposition}
\label{prop:parameter-convexity}
For fixed $\theta$, every value obtained by taking the supremum over a fixed
admissible policy class is jointly convex and coordinatewise nonincreasing
in $(K_0,K^R_0,m_0,m_1)$. For fixed cost coefficients, it is convex in
$\theta$. These properties also hold for the finite positive numerical
kernels. For the uninstalled opportunity with nonnegative costs and the never-invest policy admissible, $F_0$ is also nondecreasing in $\theta\geq0$. No joint convexity in $(\theta,m_1)$, nor monotonicity of a constrained installation value or of the entry margin in $\theta$, is asserted.
\end{proposition}
\begin{proof}See Supplement~A.1.\end{proof}

\begin{corollary}
\label{cor:maintenance-sensitivity}
If $\bar k(t)\leq\bar k_{\max}$ and $\delta_0,\delta_1\geq0$, the
time-zero uninstalled value $F_0(s;\theta,m_0,m_1)$ satisfies
\[
0\leq F_0(s;\theta,m_0,m_1)-F_0(s;\theta,m_0+\delta_0,m_1+\delta_1)
\leq(\delta_0+\theta\bar k_{\max}\delta_1)
       \int_0^T P^r(0,t;z)e^{\pi t}\,dt,
\]
where $z$ is the initial Hull--White factor in $s$ and
$P^r(0,t;z)=\E^{\Q_r}[D_{0,t}\mid Z_0=z]$.
\end{corollary}
\begin{proof}See Supplement~A.1.\end{proof}

\subsection{Why value stability does not imply policy stability}
The decision to enter depends on the difference between the two action values, rather than on their maximum alone. The following bound quantifies the effect of approximating both actions.

\begin{lemma}\label{lem:margin}
Suppose $|\widehat I-I|\leq\varepsilon_I$ and
$|\widehat W-W|\leq\varepsilon_W$ at a fixed state. Then
\begin{equation}\label{eq:marginbound}
 |(\widehat I-\widehat W)-(I-W)|\leq\varepsilon_I+\varepsilon_W.
\end{equation}
If $|I-W|>\varepsilon_I+\varepsilon_W$, the approximate and exact strict
preferences agree. Moreover,
\begin{equation}\label{eq:maxbound}
 |\max\{\widehat I,\widehat W\}-\max\{I,W\}|
 \leq\max\{\varepsilon_I,\varepsilon_W\}.
\end{equation}
\end{lemma}
\begin{proof}
Equation~\eqref{eq:marginbound} follows from the triangle inequality. A
perturbation smaller than the absolute nonzero margin cannot change its sign.
For~\eqref{eq:maxbound}, each approximate action value differs from its exact
counterpart by at most the maximum of the two error bounds; taking maxima
preserves the resulting upper and lower inequalities.
\end{proof}

Refinement alone supplies no exact-action error bounds. For strict reversals of two approximations,
\begin{equation}\label{eq:flip}
 |\Delta_c-\Delta_f|=|\Delta_c|+|\Delta_f|\leq|I_c-I_f|+|W_c-W_f|.
\end{equation}
This measures monetary disagreement, not distance to the exact boundary.

\subsection{Exact-model cessation-calendar approximation}
Restricting cessation to grid dates changes the admissible policy class even with exact transition operators. With installation dates fixed, the resulting value loss can be bounded directly.

\begin{theorem}\label{thm:calendar}
Fix a finite deterministic installation calendar $\mathcal D_I\subset[0,T)$. After installation, allow cessation at any stopping time and renewal only at the subsequent technical expiry dates. Let $\delta>0$ be such that $T/\delta$, $L/\delta$ and $t/\delta$ are integers for every $t\in\mathcal D_I$. Assume that renewal costs are nonnegative and that
\[
\E\left[\sup_{0\leq t\leq T}|D_{0,t}g_t|\right]<\infty.
\]
Let $F^*$ denote the exact-model value with this installation calendar and
unrestricted cessation, and $F^*_{\delta}$ the corresponding value when
cessation is restricted to the uniform grid of mesh $\delta$, with the same
information, installation opportunities and continuous flow integration.
Then
\[
0\leq F^*-F^*_{\delta}\leq
\delta\,\E\left[\sup_{0\leq t\leq T}|D_{0,t}g_t|\right].
\]
In particular, convergence holds along any sequence of aligned grids with
$\delta\downarrow0$.
\end{theorem}
\begin{proof}See Supplement~A.\end{proof}
This limit fixes installation dates and continuous flow integration; it is separate from numerical kernel convergence.

\section{Positive numerical approximations}\label{sec:numerics}
The expiry-cohort recursion requires discounted transitions and running rewards between decision dates. We construct and analyse two positive approximations of these quantities: a hybrid method that conditions on integrated variance and uses a spectral price kernel, and a method that composes exponentials of directional generators. Positivity is a property of the ideal operators in exact arithmetic. It is not a statement that every signed action value is nonnegative, or a certification of floating-point accuracy.

\subsection{Common propagation and Bellman framework}
To apply the same block recursion to both methods, let $q$ be the number of propagation steps per year and $h=1/q$. We keep annual installation, renewal and cessation opportunities fixed while refining propagation. For elementary discounted operators $Q_i$ and sources $c_i$, the operator and cumulative source over a decision block with indices $i=a,\ldots,b-1$ are
\begin{equation}\label{eq:block-propagation}
 P=Q_a\cdots Q_{b-1},\qquad
 C=\sum_{i=a}^{b-1}(Q_a\cdots Q_{i-1})c_i,
\end{equation}
where the empty product is the identity. Both implementations use discounted trapezoidal sources, $c_i=h(g_i+Q_i g_{i+1})/2$, and the economic maxima of Section~\ref{sec:control}. At a decision date, active continuation is computed before renewal and entry; the fresh cohort has a strictly later expiry. These same-date dependencies are therefore acyclic. The common recursion and its interpolation conventions are summarised in Supplement~B.2; changing the propagator does not change this decision logic.

A positive discounted operator is order preserving, but need not be a contraction: negative interest rates can give row sums above one. The following estimate applies to either method and separates propagation error from economic maximisation.
\begin{lemma}\label{lem:bellman-stability}
On a common finite grid, let $e_n$ be the maximum supremum-norm error across all modes at date $n$. Suppose the linear part of the approximate propagator has norm at most $\Lambda_n$. Let $\eta_n$ bound its one-step residual on the reference successor arrays, including source, operator and additive arithmetic errors, enlarged by the sum of maximal cost and arithmetic discrepancies along the same-date Bellman operations. Then
\[
 e_n\leq\eta_n+\Lambda_n e_{n+1},\qquad
 e_n\leq e_N\prod_{k=n}^{N-1}\Lambda_k+
 \sum_{j=n}^{N-1}\eta_j\prod_{k=n}^{j-1}\Lambda_k.
\]
A uniform bound on all consecutive products, together with $e_N\to0$ and $\sum_n\eta_n\to0$, implies error convergence on the comparison grids. In particular, $\Lambda_n\leq1+Ch$ gives a product bound $e^{CT}$.
\end{lemma}
The maximum and positive-part maps are nonexpansive; this gives the estimate after accounting for the acyclic same-date costs. Supplement~C provides the proof. A fixed-grid estimate does not by itself control expanding domains.

\subsection{Hybrid propagation through integrated variance}
The hybrid energy step first projects the exact CIR marginal law onto a nonuniform variance grid. Stochastic rounding preserves the mean in interior cells; the upper tail is clipped and small weights are redistributed. Conditional on the projected endpoint, a nonnegative cubature approximates $I_h=\int_t^{t+h}V_s\,ds$. Its row correction targets the mean and second moment of $I_h$ and its covariance with the endpoint. For endpoint weights $U_j$, mean $\bar v$, and targets $M>0,S,C$, feasibility is equivalent to the existence of $m_j\geq0$ satisfying
\[
 \sum_jU_jm_j=M,\qquad
 \sum_jU_j(v_j-\bar v)m_j=C,\qquad
 \sum_jU_jm_j^2\leq S.
\]
If $M=0$, nonnegativity forces $I_h=0$, so $S=C=0$ is necessary and sufficient. Supplement~B proves this criterion and describes the bridge-shaped residual rule and positive grouping. This is a moment-corrected cubature, not exact CIR bridge sampling. Feasibility is checked rather than assumed for every finite projection.

Conditional on $I_h$, the price covariance is
\[
 C_{xx}=a^2I_h+b^2h,\qquad C_{yy}=c^2I_h,\qquad C_{xy}=\rho acI_h.
\]
A constant-coefficient continuous-time Markov chain (CTMC) stencil uses axial and diagonal jumps. On price spacings $\Delta_x,\Delta_y$, its nonnegative-rate construction requires
\begin{equation}\label{eq:hybrid-stencil-condition}
 \frac{C_{xx}}{\Delta_x^2}\geq\frac{|C_{xy}|}{\Delta_x\Delta_y},
 \qquad
 \frac{C_{yy}}{\Delta_y^2}\geq\frac{|C_{xy}|}{\Delta_x\Delta_y}.
\end{equation}
Positive definiteness alone is insufficient on an arbitrary fixed stencil. The two fitted parameter sets satisfy these inequalities on square grids for every $I_h\geq0$. Exponential price moments are fitted before domain clipping, with a one-sided drift fallback when needed. Shared zero-padded fast Fourier transforms (FFTs) accelerate convolution with the resulting positive increment laws; the finite price boundary is clipped, not periodic. The ideal grouped energy operator is $\mathcal E_hf=\sum_\ell A_\ell K_\ell f$, with nonnegative endpoint/group weights $A_\ell$ and stochastic price kernels $K_\ell$.

The independent rate lattice matches the first two OU endpoint moments. Its weights are multiplied by the conditional Gaussian discount factor and a discrete deterministic shift fitted to the initial curve. Thus the product discounted kernel is positive. Finite FFT evaluation, tail truncation and rounding remain separate numerical errors. Kernel normalisation and removal of tiny negative roundoff coefficients in the FFT construction are not clipping of the computed waiting or signed continuation values.

The intermediate economic grid uses $x_i=y_i=-H_{\rm grid}+i\Delta$, $H_{\rm grid}=3.6$, $n_x=73$, $\Delta=0.10$, $v_j=48(j/K_V)^4$, $K_V=24$, $q=6$ and $L_{\rm int}=64$ integrated-variance groups. The finer hybrid reference has $n_x=145$ and $K_V=48$. The root variance is the singleton $v=1$. The rate spacing is $\sigma_r\sqrt h$ with a six-stationary-standard-deviation cap, so changing $q$ also changes the rate lattice. The grouping parameter $L_{\rm int}$ is unrelated to the equipment life $L$. Supplement~B records the full stencil, grouping, rate and implementation specifications.

\subsection{Positive exponential directional splitting}\label{sec:strang}
Write the generator of the centred state $(x,y,v,z)$ as $\mathcal L=\mathcal L_x+\mathcal L_y+\mathcal L_d+\mathcal L_v+\mathcal L_z$. Set $\beta=|\rho ac|$ and $e=\operatorname{sgn}(\rho ac)$, omitting the diagonal direction if $\beta=0$. Under
\begin{equation}\label{eq:strang-stencil}
 \beta\leq\min(a^2,c^2),
\end{equation}
the price part admits the nonnegative directional decomposition
\begin{align*}
 \mathcal L_x&=\mu_X\partial_x+\tfrac12[(a^2-\beta)v+b^2]\partial_{xx},\\
 \mathcal L_y&=\mu_Y\partial_y+\tfrac12(c^2-\beta)v\partial_{yy},\qquad
 \mathcal L_d=\tfrac12\beta v(\partial_x+e\partial_y)^2.
\end{align*}
The remaining directions are the CIR and OU generators. Nonnegative directional decompositions and their stencil restrictions are established techniques \citep{ngoHuang,reisingerNonlocal}; condition~\eqref{eq:strang-stencil} is a sufficient restriction for this particular construction, not a result for arbitrary covariance matrices.

Let $Q_x,Q_y,Q_d,Q_v,Q_z$ be conservative directional grid generators. Interior diffusion differences use centred formulas, with upwind drift when the centred rates would be negative. Artificial endpoints retain inward rates. At the natural CIR boundary, $Q_vf(0)=\kappa[f(h_+)-f(0)]/h_+$, so zero is not absorbing. The precise nonuniform formulas and diagonal reflection are given in Supplement~E. Define $A_z=Q_z-\operatorname{diag}(z)$ and $\Phi(t)=\int_0^t\phi(s)\,ds$. The ideal step is
\begin{align}
 E_h&=e^{hQ_x/2}e^{hQ_y/2}e^{hQ_d/2}e^{hQ_v}
       e^{hQ_d/2}e^{hQ_y/2}e^{hQ_x/2},\label{eq:strang-energy}\\
 K_h(t)&=e^{-[\Phi(t+h)-\Phi(t)]}e^{hA_z}E_h.\label{eq:strang-product}
\end{align}
Each conservative exponential is stochastic and $e^{hA_z}$ is nonnegative. The rate factor commutes with the energy factors. The implementation exploits this independence to apply one annual rate exponential to continuation and to evaluate the accumulated source through the equivalent separated energy/rate expression. With exact exponentials this is an algebraic rearrangement, not another splitting approximation.

Line exponentials are evaluated by nonnegative uniformisation, scaling and squaring, and controlled row-tail trimming. These operations approximate the exponential without clipping option values. The native comparisons use 24 variance intervals, an additional node at $v=1$, and 49 rate nodes. The price grid and annual decision calendar are common to the hybrid method, but the variance representation, rate discretisation and boundary treatment are not identical. Accordingly, matching $n_x$ and $q$ does not match the entire semidiscrete problem.

\subsection{Convergence: common argument and distinct guarantees}\label{sec:convergence}
For the hybrid method, local generator consistency follows from the endpoint moment conditions, vanishing moment errors in the integral cubature and the monotone price stencil (Supplement~C). Passing to the full economic recursion requires more than local consistency.
\begin{proposition}\label{prop:fixed-calendar-convergence}
Fix the finite union of installation, cessation, reachable expiry and terminal dates. Let $\mathcal P_{n,m},C_{n,m}$ be positive discounted block operators and sources, with consistent interpolation, and let $\mathcal P_n,C_n$ be their exact counterparts. Suppose a continuous envelope $\Gamma\geq1$ bounds all exact and approximate successor values up to a common constant. Assume, locally uniformly in starting states, that:
\begin{enumerate}[label=\alph*)]
\item $\mathcal P_{n,m}f\to\mathcal P_nf$ for every continuous $f$ with $|f|\leq C\Gamma$, and $C_{n,m}\to C_n$;
\item the discounted kernels have uniformly vanishing $\Gamma$-weighted mass outside exhausting compact sets;
\item terminal values, action costs and same-date interpolations converge locally uniformly, and exact successor values are continuous in this growth class.
\end{enumerate}
Then $A,J^u,F$ converge locally uniformly. Strict decisions eventually agree uniformly on compact sets with a positive lower bound on the exact action gap.
\end{proposition}
The proof splits successor expectations into compact and tail contributions, then uses backward induction and nonexpansiveness of the maxima. Supplement~C gives the details. For the hybrid method, compact containment and discounted uniform integrability remain assumptions. One sufficient localisation route also requires $\Delta_{v,m}^2/h_m\to0$ and vanishing pruning, clipping and FFT errors (Supplement~D). Neither the fixed production caps nor a fixed arithmetic tolerance certify this limit.

For the exponential splitting, these probabilistic conditions can instead be established for a specified refining family. Put
\[
 B_p=\tfrac12p^2(a^2+c^2+2\beta),\qquad p=1,2.
\]
\begin{theorem}\label{thm:strang-main}
Consider model P with the independence assumptions of Section~\ref{sec:model}, the fixed annual decision calendar, deterministic finite nonnegative action costs and terminal value zero. Let $g$ be continuous in the state, piecewise continuous in time with finitely many deterministic breaks, and satisfy $|g(t,s)|\leq C(1+e^x+e^y)$. Assume~\eqref{eq:strang-stencil}, bounded $\phi$ on $[0,T]$, and constants $\eta,\lambda>0$ such that
\begin{equation}\label{eq:strang-moments}
 \kappa p\eta-\tfrac12\xi^2(p\eta)^2>B_p\quad(p=1,2),
 \qquad \kappa_r\lambda>1.
\end{equation}
Use the directional discretisation of Supplement~E on square price boxes, nonnegative variance grids containing zero, and symmetric rate intervals. Let all domain caps tend to infinity, the largest spacing tend to zero and $h=1/q\to0$, with consistent treatment of the finitely many reward breaks. Then, with exact directional exponentials, the values and signed action values converge locally uniformly on grid nodes to their diffusion counterparts. Positive consistent local interpolation preserves convergence. Decisions eventually agree on compact sets where the best action is uniformly separated from the others. No Courant--Friedrichs--Lewy (CFL) type space--time coupling is required for this exact-exponential limit.
\end{theorem}
The proof, given in Supplement~E, represents the composition as a rapidly switched Markov chain. Local consistency includes $v=0$, and compact containment identifies the diffusion limit. The decisive estimate is a grid-independent bound on discounted moments with weights
\[
 w_p(s)=e^{p\eta v}\cosh(px)\cosh(py)\cosh(p\lambda z),\qquad p=1,2.
\]
Since $w_1^2\leq w_2$, the estimate supplies uniform integrability for the exponentially growing rewards and permits passage through the finite-cohort Bellman recursion. No strict Feller condition is imposed. Both fitted phases satisfy~\eqref{eq:strang-stencil} and~\eqref{eq:strang-moments}, as verified from the unrounded inputs in Supplement~E. The theorem gives neither a joint convergence rate nor convergence of entire free boundaries at zero margins. It does not cover the jump-model pilot.

\begin{proposition}\label{prop:strang-fixed-main}
On a fixed admissible spatial grid, the exact product~\eqref{eq:strang-product} has local homogeneous error $O(h^3)$ and global homogeneous error $O(h^2)$ relative to the semidiscrete evolution. If the finite-grid reward and the continuous shift integral $\Phi$ are piecewise $C^2$ on finite partitions with bounded one-sided derivatives through order two, and reward jumps are integrated by the consistent fractional-coverage rule described in Supplement~E, the full fixed-calendar recursion has temporal error $O(h^2)$.
\end{proposition}
This is the classical symmetric-splitting order \citep{strang,jahnkeLubich}, combined with source quadrature and the finite Bellman recursion. Mere Lipschitz regularity of $\Phi$ would not justify the source estimate. The constants depend on the spatial grid; the result is not a uniform second-order statement under joint refinement.

Approximate exponentials require additional accumulated-error control. A sufficient condition in Supplement~E is $q\varepsilon G\exp(2TR)\to0$, where $\varepsilon$ bounds the actual normalised per-factor error after squaring and trimming, $G$ bounds rewards and costs on the grid, and $R$ bounds the possible discount amplification. Fixed double precision and a fixed tail tolerance do not satisfy such a limit automatically. The conservative sufficient mesh thresholds used in the proof are not all met by the production grids; they are asymptotic conditions, not finite-grid acceptance tests. Supplement Table~S.2 distinguishes the guarantees from finite-run evidence. The exact-model cessation-calendar approximation in Theorem~\ref{thm:calendar} remains a separate, subsequent limit, with installation dates held fixed.

\section{Numerical accuracy and computational efficiency}\label{sec:numerical}
To compare the computational efficiency of the two schemes, we measure discrepancies and wall times on a common initial-state slice using two fine numerical references. This comparison complements the earlier hybrid benchmarks of individual propagation components and the economic production grid, as well as the simulation-law policy checks in Section~\ref{sec:policyvalidation}. The three types of evidence address distinct questions; none is a substitute for the others.

\subsection{Benchmark design and timing protocol}\label{sec:workprecision}
The native experiment fixes phase F0, central economic inputs, annual decisions, $V_0=1$, $Z_0=0$ and horizons of ten and twenty years. The candidate matrix combines five price-grid sizes, $n_x\in\{49,73,97,145,193\}$, and six propagation frequencies, $q\in\{1,2,6,12,24,48\}$, for both methods. Resource limits led to the omission of 24 of the 120 potential cases. All 96 selected cases completed: 42 hybrid and 54 Strang configurations. The main comparison uses only the 42 common $(T,n_x,q)$ pairs (23 at ten years and 19 at twenty years). The remaining Strang configurations inform its own refinement study, not the primary efficiency frontier. Both methods use the same price domain, but their variance grids, rate discretisations and boundary treatments differ as described in Section~\ref{sec:numerics}.
Wall times use four threads on an Intel Core i7-12700 under Windows/MSVC, excluding compilation and hybrid operator export; method-specific output overhead is retained. Thirty configurations whose earlier times were below 60 seconds have ten fresh repeats (means replace old times); the remaining 66 retain 56 single observations and ten medians of three. Small timing differences, especially with single runs, do not establish statistically significant superiority; Supplement~F reports dispersion, median and export sensitivities.

\subsection{Accuracy indicators and two numerical references}
To compare configurations on different native grids without discarding information about the two actions, let $I_c$ and $W_c$ denote the signed immediate-installation and waiting arrays for configuration $c$. We interpolate them separately, bilinearly in centred log net-price coordinates, onto the common gross-price mesh $\mathcal D$,
\[
 P=1.30,1.305,\ldots,2.60,\qquad
 G=0.50,0.505,\ldots,1.20,
\]
containing 36,801 points. Extrapolation is prohibited. Only then are $F_c=\max(I_c,W_c)$ and $\Delta_c=I_c-W_c$ formed. Strictly positive margins mean entry; exact ties mean waiting. This is a geometric initial-price slice, not a probability-weighted sample or the full four-dimensional state space.

The hybrid reference $H^\star$ uses $n_x=145$, $q=6$ and 48 variance intervals, outside the timing matrix. The Strang reference $S^\star$ uses $n_x=193$, $q=48$, 24 variance intervals and 49 rate nodes. For the primary indicator define
\begin{equation}\label{eq:dual-reference-error}
 \mathcal E_F(c)=\max_{r\in\{H^\star,S^\star\}}
 \frac{1}{36801}\sum_{s\in\mathcal D}|F_c(s)-F_r(s)|.
\end{equation}
The maximum discrepancy avoids favouring one reference but is not an exact-error bound. Define $\mathcal E_I,\mathcal E_W,\mathcal E_\Delta$ analogously. By the triangle inequality $\mathcal E_F\geq d/2$, where $d$ is the reference-to-reference mean absolute error (MAE; EUR~0.784335 and 1.613871 for 10 and 20 years). The references may share bias. Table~\ref{tab:reference-agreement-main} reports reference agreement on the common rectangle and native nodes. Agreement is particularly close at common nodes, where no interpolation is required. This suggests an interpolation contribution to the slice discrepancies but does not isolate it or establish accuracy elsewhere. All principal metrics and efficiency selections have been reconstructed from the 88 native initial surfaces; Supplement~F gives the reference comparisons, limitations and verification.

\begin{table}[htbp]\centering\small
\caption{Agreement of the two numerical references on the common initial-price slice. Monetary quantities are in EUR. The common-node comparison avoids interpolation at those 72 price points; neither reference is exact.}\label{tab:reference-agreement-main}
\begin{tabular}{lrr}\toprule
Indicator & $T=10$ & $T=20$\\\midrule
Hybrid reference, central value & 2,307.7547 & 6,100.4878\\
Strang reference, central value & 2,307.7586 & 6,100.5787\\
Value MAE, 36,801 points & 0.7843 & 1.6139\\
Margin MAE, 36,801 points & 0.4257 & 0.4277\\
Value MAE, 72 common nodes & 0.0798 & 0.1490\\
Entry disagreements, 36,801 points & 16 & 15\\
Entry disagreements, 72 common nodes & 0 & 0\\
\bottomrule\end{tabular}\end{table}

\subsection{Work--precision and complementary performance}
\begin{figure}[htbp]\centering
\includegraphics[width=\linewidth]{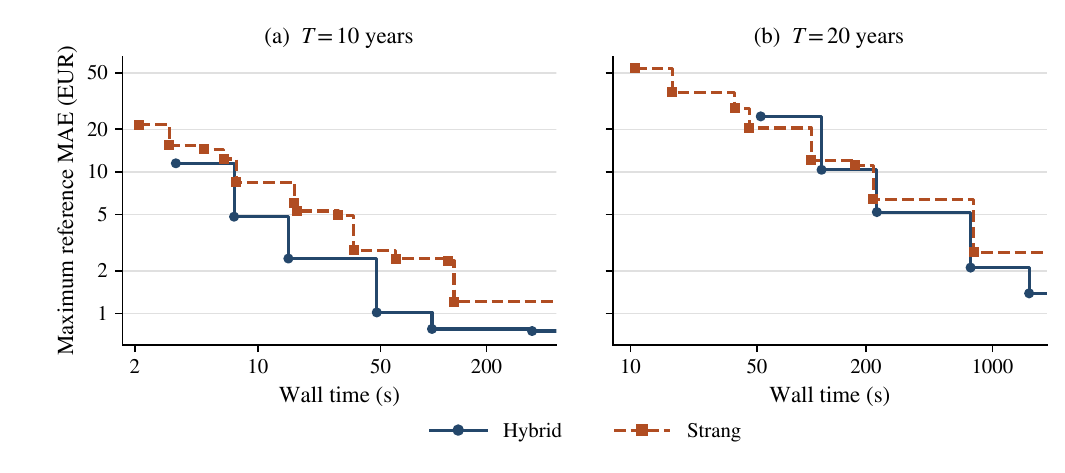}
\caption{Work--precision on the 42 common configuration pairs: within-method nondominated frontiers. Markers are tested configurations; horizontal segments indicate the best observed discrepancy at larger wall-time budgets, not new computations. The ordinate is the maximum of the two reference MAEs in~\eqref{eq:dual-reference-error}, not a certified exact-solution error. Both axes are logarithmic. Reference self-comparisons are excluded.}\label{fig:workprecision}
\end{figure}

To compare efficiency at a prescribed discrepancy tolerance $\epsilon$, we define the empirical cost of method $a$ as the least observed wall time satisfying that tolerance:
\begin{equation}\label{eq:empirical-work}
 \mathcal W_a(\epsilon)=\min\{t_c:c\in\mathcal C_a^{\rm paired},\ \mathcal E_F(c)\leq\epsilon\},
\end{equation}
with value $+\infty$ when no tested configuration qualifies. This is a minimum over observed configurations, not an optimised continuum of meshes. Figure~\ref{fig:workprecision} shows the within-method nondominated envelopes. Each step is the lowest discrepancy attained within a given wall-time budget; markers identify observed configurations. The complete scatter plot and timing-repeat distinction are in Supplement Figure~S.2.

At identical $n_x$ and $q$, Strang is faster in 41 of the 42 pairs, under either fresh means or medians. This comparison does not imply superior work--precision. The hybrid scheme is particularly competitive with one or two propagation steps per year, whereas Strang gains a substantial relative speed advantage when time is refined. Table~\ref{tab:workprecision} gives the fastest qualifying paired configurations, selected before rounding the errors. At ten years and EUR~5 tolerance, hybrid takes 7.33 seconds and Strang 28.69 seconds; at EUR~2 they take 47.51 and 130.67 seconds. At twenty years and EUR~5 they take 757.83 and 787.88 seconds, a much smaller difference with only one observation each. At looser tolerances either method can be fastest. Differences between discretisations, not just the cost of a single propagation, determine this behaviour.

\input{tables/workprecision109.tex}
The Pareto memberships are unchanged under median timing replacement. Including historical hybrid export costs can reverse close comparisons; Supplement~F reports the full sensitivity.

\subsection{Refinement and policy evidence}\label{sec:jointrefinement}
At fixed $n_x=145$, the Strang central-value successive-difference orders at $q=12,24,48$ are 1.991 and 1.992. At $n_x=193$, the full-slice mean value changes from $q=24$ to 48 are EUR~0.0279 and 0.0625 for the two horizons. These observations are consistent with Proposition~\ref{prop:strang-fixed-main}, not joint convergence rates or estimates of the error against the exact diffusion. Across the 42 matched pairs the maximum absolute margin of either method at a disagreement is EUR~3.90 (10 years) and EUR~4.23 (20 years), not an exact-policy regret bound. Earlier hybrid refinement changes the twenty-year central value from EUR~6,101.11 to 6,100.49, with slice MAE EUR~8.56; all six prespecified empirical criteria pass. However, some variance-transform diagnostics fail their original $0.01\%$ tolerance, with maximum relative error $0.11325\%$. Renewal and cessation require separate checks; the saved fine checkpoint does not recover the signed continuation at one usable-equipment state. Supplements~H, L, M and J preserve the detailed evidence, including adverse results.

\section{Simulation-law policy checks and information relaxation}\label{sec:policyvalidation}
Agreement between numerical references does not by itself establish the quality of a feedback policy. As a separate check on selected hybrid policies, we use approximate simulation laws with exact CIR endpoints, approximate integrated variance and cash-flow quadrature. Under such a law, the expected reward of a fixed feasible policy is a lower bound for the optimum. Information relaxation \citep{ab,bss} yields an upper bound in expectation when penalties are conditionally centred: for the discounted local reward plus successor value $H_n$, use $H_n-\E[H_n\mid\mathcal F_{t_n}]$ (estimated by fresh conditional inner draws). The physical state, transition, reward, discount and successor must agree in both terms. The relaxed maximisation must be solved over all feasible mode sequences. The source inspection supports this construction but does not certify historical executions or empirical centring. Bounds concern the simulated law, not exact-diffusion error (Supplement~G).

At year ten ($G=0.80$, $v=16/27$, $z=0$), the tests at petrol EUR~1.425/litre (renewal due) and EUR~1.18/litre (usable equipment) support retirement and continuation, respectively; their nominal forced-first enclosures are EUR~$[-26.44,-16.99]$ and $[31.57,40.80]$. The expected primal--dual gaps (EUR~3.76 and 6.96) are small in absolute terms but the latter is material relative to the active value. Paired resolution comparisons are favourable but do not bound simulation bias. See Supplement~J.

\subsection{Complete entry and expiry-cohort policy}\label{sec:full-validation}
The complete entry policy can be assessed by comparing the bounds for its two initial actions. Let $B,W$ be the optimal simulated-law values conditional on committing to installation (including operation during the first decision interval) or waiting at time zero. If $L_B,U_B,L_W,U_W$ are their separate primal and dual estimators, weak duality yields
\[
 \E[L_B-U_W]\leq B-W\leq\E[U_B-L_W].
\]
The inequalities concern expectations under the same simulated law and the stated centring and integrability assumptions; finite Monte Carlo samples need not preserve them. They permit a direct assessment of the entry decision, not just of the maximum value.

For the twenty-year F0 policy, 4,096 outer paths and 128 inner draws give paired initial-action margin enclosures EUR~$[350.77,357.46]$ at the reference state and $[-446.94,-431.77]$ at petrol 1.50 and LPG 0.80 EUR/litre ($v=1,z=0$). Their signs support the grid decisions under the centring assumptions. The initial branches are forced separately, and the 95\% enclosures are nominal asymptotic intervals for each state. The intermediate waiting-state value exceeds its nominal optimum enclosure by EUR~5.12; the fine value lies inside. The intermediate margin is also just outside its paired enclosure. Two earlier raw-versus-controlled diagnostics for the usable-equipment policy remain unexplained, despite a favourable independent raw-only replay on 131,072 paths. These are marginal/asymptotic sampling diagnostics, not joint confidence regions or exact-model certificates. Supplement~K gives the full policy construction, estimates, adverse diagnostics and statistical qualifications.

\section{Economic results}\label{sec:economicresults}
We now apply the investment recursion to the LPG conversion problem, examining how mileage, horizon, renewal costs and price assumptions affect both value and entry timing. The scenario comparisons use archived intermediate-grid hybrid valuations rather than a Strang rerun of every scenario; they are conditional valuations, not realised savings or forecasts.

\subsection{Mileage, horizon and initial investment}
At the reference state ($P=2.0191122$, $G=0.784338$ EUR/litre, $v=1,z=0$), entry is immediate in all ten renewable mileage/horizon scenarios (Table~\ref{tab:mileage-main}). At 7,500 km/year, increasing $T$ from 10 to 20 years raises $F$ from EUR~2,308 to 6,101 but reduces the entry margin from EUR~368 to 353. Conditional petrol-price crossings at LPG EUR~0.80/litre fall with mileage, but their ranking across horizons reverses: 1.958 versus 1.895 at 5,000 km/year and 1.395 versus 1.410 at 20,000 km/year. The longer horizon increases the value in all five mileage scenarios, but does not uniformly increase the immediate-entry margin. These are finite slice crossings, not global thresholds. Supplement~O gives the complete mileage and entry/renewal boundary results.

\begin{table}[htbp]\centering\small
\caption{Mileage and horizon at the reference price state. Values and immediate-minus-wait margins $\Delta$ in EUR. Renewal is allowed; $F=I$ in these scenarios.}\label{tab:mileage-main}
\begin{tabular}{rrrrr}\toprule
&\multicolumn{2}{c}{10 years}&\multicolumn{2}{c}{20 years}\\\cmidrule(lr){2-3}\cmidrule(lr){4-5}
km/year & $F$ & $\Delta$ & $F$ & $\Delta$\\\midrule
5,000&785.69&109.30&3,035.01&147.40\\
7,500&2,308.12&367.62&6,101.11&352.54\\
10,000&3,831.46&534.49&9,185.16&514.35\\
15,000&6,878.93&844.43&15,369.54&824.10\\
20,000&9,926.80&1,150.10&21,561.47&1,130.39\\
\bottomrule\end{tabular}\end{table}

\subsection{Time evolution of the entry regions}
\begin{figure}[!tb]\centering\includegraphics[width=.98\linewidth]{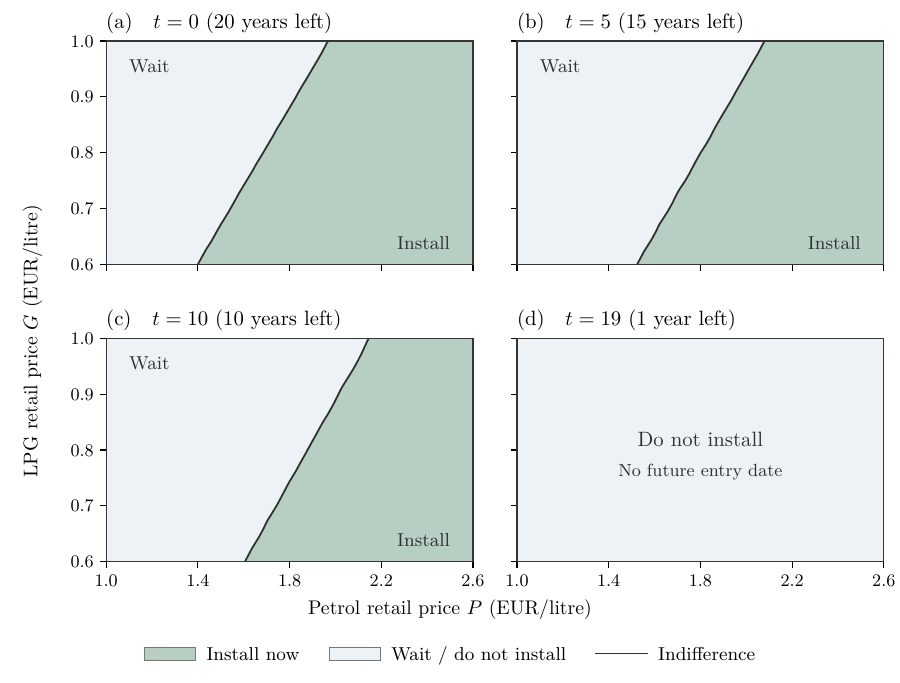}
\caption{Conditional optimal entry regions at four annual decision dates, $T=20$, F0, 7,500 km/year, $v=1,z=0$. Green denotes a positive entry margin, blue a negative margin, and the dark curve indifference. Axes show nominal tax-inclusive retail prices; the underlying interpolation uses real log net prices. In panel (d), waiting gives zero continuation value and is equivalent to never converting. The empty exercise region refers only to the plotted rectangle.}\label{fig:regions98}\end{figure}

Figure~\ref{fig:regions98} shows conditional entry slices at years 0, 5, 10 and 19 for the twenty-year central scenario. Zero contours use separately interpolated signed actions, without extrapolation or imposed threshold shape.

At LPG EUR~0.80/litre the crossing increases from 1.685 to 1.801 and 1.878 EUR/litre at years 0, 5 and 10. At year 19 there is no later entry date, waiting has zero value and immediate entry is suboptimal throughout the plotted rectangle. These are conditional slices, not trajectories or a global monotonicity result.

\subsection{The economic role of renewal and equipment costs}
At 7,500 km/year and $T=20$, higher equipment costs reduce value and raise the conditional entry crossing (Table~\ref{tab:cost97}). A sunk installation cost does not affect the already-installed renewal decision.

\begin{table}[htbp]\centering\caption{Equipment-cost and renewal sensitivity, $T=20$, 7,500 km/year. Values and margins in EUR; conditional entry crossing in EUR/litre at LPG EUR 0.80/litre.}\label{tab:cost97}
\small\begin{tabular}{lrrrrr}\toprule
Scenario & $I$ & $W$ & $F$ & $\Delta$ & Crossing\\\midrule
Installation 1,400&6,501.11&6,137.98&6,501.11&363.12&1.626\\
Reference&6,101.11&5,748.57&6,101.11&352.54&1.685\\
Installation 2,400&5,501.11&5,173.69&5,501.11&327.42&1.768\\
Replacement 500&6,255.82&5,894.04&6,255.82&361.78&1.668\\
Replacement 900&5,951.00&5,608.34&5,951.00&342.66&1.701\\
No renewal&2,308.12&3,111.53&3,111.53&-803.40&--\\
\bottomrule\end{tabular}\end{table}

Removing renewal leaves the vehicle horizon at 20 years but caps each installation at ten years. Immediate entry is then worth EUR~2,308.12 and waiting EUR~3,111.53, reversing the decision. Allowing renewal increases the optimum by EUR~2,989.58 (96\% relative to no renewal). This is a comparison of nested feasible sets, not compulsory replacement. Without renewal, no entry crossing occurs on the scanned sections (Supplement~O).

\subsection{Matched valuation of flexibility}
To separate the benefits of adaptive equipment decisions from those of choosing the entry date, compare three nested policy classes. Let $D=\max(0,N_{\rm fix})$ for immediate installation with a fixed operating and renewal schedule, and $J=\max(0,I_0)$ for immediate entry with adaptive equipment decisions or no investment. Under the same numerical law and cash flows, $F_0\geq J\geq D$. The operational/renewal premium $J-D$ is EUR~19.78 and 170.88 for the two reference horizons; the entry-timing premium $F_0-J$ is zero there, but EUR~803.40 without renewal over twenty years. At the alternative state ($P=1.50$, $G=0.80$), the twenty-year immediate value is positive (EUR~901.60), yet waiting is superior by EUR~447.80. These are not differences between stochastic and deterministic price-law valuations; fuel-choice flexibility is common to all investing policies. Detailed restricted-policy comparisons are in Supplement~O.

\subsection{Economic consequences of the constant-price assumption}\label{sec:constant-price}
\begin{figure}[!tb]\centering
\includegraphics[width=.98\linewidth]{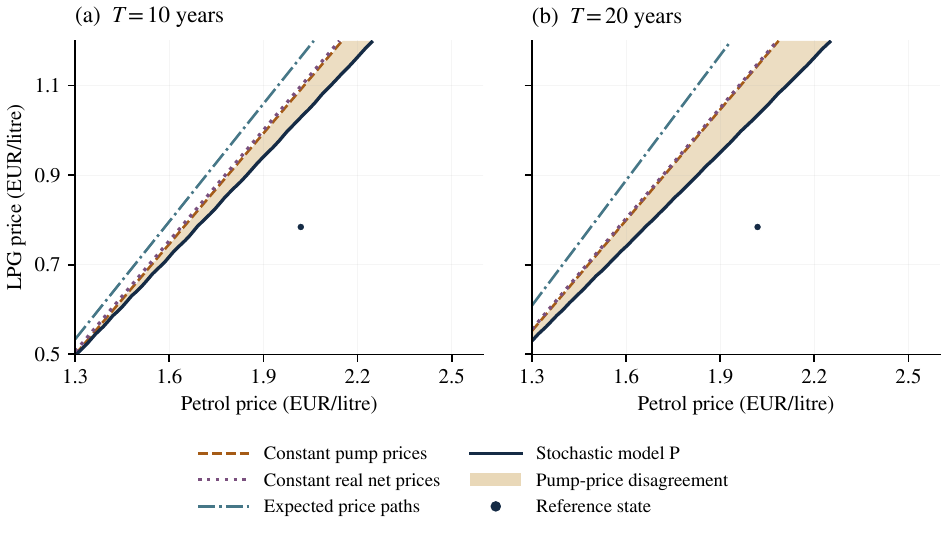}
\caption{Initial entry boundaries under the deterministic price assumptions and stochastic model P, F0, 7,500 km/year, $v=1,z=0$. Contours are computed from signed entry margins on the common nominal-price mesh. The shaded region is where constant pump prices favour immediate entry but the stochastic model favours waiting; the dot marks the reference price state.}\label{fig:constant-price}
\end{figure}

We compare stochastic model P with optimised deterministic schedules using constant nominal pump prices, constant real net prices, or expected pump-price paths from the affine transform. All keep costs, mileage, technical life and annual decisions unchanged; deterministic discount factors replace adaptive rate decisions. At $P=1.50$, $G=0.80$ and $T=20$, all three deterministic models choose never to invest, whereas stochastic waiting is worth EUR~1,349.40. At $P=1.62$ they favour entry, while the stochastic model favours waiting by EUR~124.54. Figure~\ref{fig:constant-price} shows the corresponding boundaries (Supplement~P gives all margins and methods).

On the 36,801-point F0 rectangle the constant-pump and stochastic decisions disagree at 3.96\% and 7.11\% for the two horizons; the expected-path discrepancies are 8.87\% and 14.46\%. These are geometric frequencies, not probabilities. In the observed reversals deterministic entry is preferred but stochastic waiting is optimal; this is not a universal ordering. The expected-path benchmark controls mean price growth but not the convex positive-part fuel saving. Jensen's inequality for fixed schedules does not order the immediate-minus-wait difference; nor is a change of law a pure option premium.

\subsection{Model sensitivity}\label{sec:model-uncertainty}
Sensitivity to the sampling phase and to the stochastic specification can affect the valuation in different ways. Replacing F0 by F1 lowers the intermediate reference values by about 1.7\% and 2.5\% without reversing entry. This is sampling-offset sensitivity, not parameter uncertainty.

Table~\ref{tab:matched-main} gives the matched coarse-grid F1 pilot using the historical $K=12$ likelihood fits SV, P, SVJ and PJ. All eight runs use the same annual decision and propagation dates, a $25\times25$ price grid (log half-width 2.4), 12 variance intervals and 24 integrated-variance groups, with the reference price proxies, curve, $V_0=1$, and 7,500 km/year. The likelihood resolution is distinct from the numerical variance resolution. The fitted parameters are held fixed, with zero log drifts; no likelihood is re-optimised. J adds independent compound-Poisson jumps to LPG log prices with centred Gaussian marks.

\begin{table}[htbp]\centering\caption{Phase-1 matched $K=12$ calibration sensitivity: hybrid value and immediate-minus-wait action gap in EUR.}\label{tab:matched-main}
\begin{tabular}{lrrrr}\toprule & \multicolumn{2}{c}{10 years}&\multicolumn{2}{c}{20 years}\\\cmidrule(lr){2-3}\cmidrule(lr){4-5} Model&Value&Gap&Value&Gap\\\midrule
SV & 2860.96 & 348.50 & 8124.77 & 332.47\\
P & 2326.15 & 360.14 & 6169.84 & 345.25\\
SVJ & 2205.33 & 367.10 & 5666.68 & 353.51\\
PJ & 2174.15 & 368.23 & 5540.52 & 354.80\\
\bottomrule\end{tabular}\end{table}

All four grid policies choose immediate entry. The twenty-year values relative to P are 31.7\% higher for SV, 8.2\% lower for SVJ and 10.2\% lower for PJ, exceeding the changes in the separate reference-model grid-refinement experiment. This reflects different fitted laws, not jumps alone. The comparison is a coarse-grid sensitivity pilot, not production-grid refinement, independent simulation validation or a confidence interval. Online Resource~2, Section~N.1, gives the full inputs and design.

\section{Conclusions}\label{sec:conclusions}
The main implication of endogenous expiry is that the timing of entry also determines the timing of renewal. The cohort recursion captures this structure efficiently and shows why convex values need not imply a single entry threshold. The two positive numerical methods exhibit complementary work--precision performance: matched-grid speed alone does not rank them at equal empirical accuracy. Hybrid convergence is conditional; the splitting theorem concerns the ideal refining family. Neither certifies finite floating-point runs.

In the LPG application, renewal can reverse entry, and even an optimised expected-price schedule can disagree materially with stochastic decisions. These findings are conditional on the valuation law, full information, fixed nominal excises, exogenous mileage and deterministic retirement. Model specification matters more than some observed numerical refinements. The targeted simulation checks provide additional but conditional evidence; failed local tolerances, a nominal enclosure exception and unresolved raw/control-variate diagnostics delimit their scope.

\section*{Supporting information}
The supplementary material is organised into two parts, available as ancillary PDFs on arXiv: Online Resource 1 (ESM\_1.pdf, Sections A--K) contains mathematical proofs, numerical specifications, the main comparison and policy validation; Online Resource 2 (ESM\_2.pdf, Sections L--S) contains additional empirical and economic evidence and provenance. Online Resource 3 denotes the companion replication package, prepared for separate distribution via the research repository. It supports the checks specified in Supplement~S, not a complete rerun of every production calculation.

\section*{Data and code availability}
The versioned baseline GitHub release v1.1.0 \citep{replicationArchive} supplies fuel-price and HICP data, the Bloomberg workbook (institutional subscription) and derived curve, MATLAB sources and historical evidence. The companion replication package (Online Resource 3) contains the native sources, 96-run summary, 300 new timing observations, 88 recovered principal surfaces and post-processing and audit scripts. All 72 available historical surface hashes agree; 16 have new identifying hashes. The 12 unmatched Strang surfaces, some historical economic outputs, large policy tensors, operator binaries and complete logs are not supplied. Further retained records are available on reasonable request. The companion package is distinct from the versioned baseline release; see the research repository at \url{https://github.com/andreamolent/LPG-Real-Options-Reproducibility} for distribution information. The baseline Lean 4 checks cover selected finite-state results only. Supplement~S documents scope and provenance.

\section*{Statements and Declarations}
\subsection*{Funding}
This research received no external funding.
\subsection*{Competing interests}
The author declares no competing interests.
\subsection*{Author contributions}
Andrea Molent: Conceptualization, methodology, software, validation, formal analysis, investigation, data curation, visualization, writing -- original draft, and writing -- review and editing.
\subsection*{Use of generative artificial intelligence}
ChatGPT (OpenAI) was used to assist with drafting and language revision, development and review of MATLAB, Python and C++ code, preparation of Lean 4 formalizations, numerical post-processing and verification scripts, and formulation and revision of mathematical arguments. The baseline Lean proofs were machine-checked only within the documented scope; this does not certify the other arguments or implementations. The author is responsible for reviewing the mathematical reasoning, code, sources and results and for the final content of the manuscript.

\FloatBarrier
\begingroup\footnotesize\setlength{\bibsep}{0pt}\setlength{\parskip}{0pt}\setlength{\baselineskip}{10pt}
\endgroup
\end{document}

%% file: model_selection115.tex
\begin{table}[htbp]\centering\small
\caption{Matched model-selection screens: differences in Akaike and Bayesian information criteria relative to model P within each phase and each screen (negative values favour the alternative). Each phase uses $n=99$ paired observations. $d$ is the number of fitted parameters; $K$ is the likelihood resolution. The panels must not be pooled.}\label{tab:selection-main}
\begin{tabular}{lrrrrr}\toprule
& &\multicolumn{2}{c}{F0}&\multicolumn{2}{c}{F1}\\\cmidrule(lr){3-4}\cmidrule(lr){5-6}
Model&$d$&$\Delta$AIC&$\Delta$BIC&$\Delta$AIC&$\Delta$BIC\\\midrule
\multicolumn{6}{l}{\emph{A. Recent correlation screen ($K=24$)}}\\
SV&5&14.63&12.03&10.37&7.77\\
P&6&0.00&0.00&0.00&0.00\\
PL&8&1.04&6.23&1.77&6.96\\
IL&7&1.21&3.81&1.10&3.69\\
AllL&9&2.97&10.76&3.67&11.46\\
Full&11&2.35&15.33&6.77&19.75\\
\midrule
\multicolumn{6}{l}{\emph{B. Historical jump screen ($K=12$)}}\\
SV&5&13.85&11.25&10.75&8.16\\
P&6&0.00&0.00&0.00&0.00\\
SVJ&7&6.66&9.26&-5.71&-3.11\\
PJ&8&0.91&6.10&-5.37&-0.18\\
\bottomrule
\end{tabular}\end{table}

%% file: tables/workprecision109.tex
\begin{table}[htbp]\centering\small
\caption{Fastest tested paired configurations meeting the value tolerance in~\eqref{eq:dual-reference-error}. $r$ is the number of timing observations: $r=10$ uses the fresh mean, $r=3$ the historical median, and $r=1$ the sole historical observation. Times exclude hybrid export and compilation.}\label{tab:workprecision}
\setlength{\tabcolsep}{5pt}\begin{tabular}{rrrrrrrrrr}\toprule
& & \multicolumn{4}{c}{Hybrid} & \multicolumn{4}{c}{Strang}\\
\cmidrule(lr){3-6}\cmidrule(lr){7-10}
$T$ & Tol. (EUR) & $n_x$ & $q$ & Time (s) & $r$ & $n_x$ & $q$ & Time (s) & $r$\\\midrule
10 & 2 & 145 & 1 & 47.51 & 10 & 145 & 6 & 130.67 & 1\\
10 & 5 & 73 & 1 & 7.33 & 10 & 73 & 12 & 28.69 & 10\\
10 & 10 & 73 & 1 & 7.33 & 10 & 73 & 2 & 7.55 & 10\\
10 & 25 & 49 & 1 & 3.42 & 10 & 49 & 1 & 2.10 & 10\\
20 & 5 & 145 & 1 & 757.83 & 1 & 145 & 6 & 787.88 & 1\\
20 & 10 & 97 & 1 & 229.94 & 1 & 97 & 6 & 219.60 & 3\\
20 & 12 & 73 & 1 & 113.76 & 1 & 73 & 12 & 175.06 & 3\\
20 & 25 & 49 & 1 & 52.48 & 10 & 73 & 2 & 45.45 & 10\\
\bottomrule\end{tabular}\end{table}